\documentclass[12pt]{article}

\usepackage[a4paper,left=30mm,right=20mm,top=20mm,bottom=20mm]{geometry}
\usepackage{graphics}
\usepackage{amsmath}
\usepackage{epsfig}
\usepackage{cite}
\usepackage{xcolor}

\newcommand{\bea}{\begin{eqnarray}}
\newcommand{\eea}{\end{eqnarray}}
\newcommand{\be}{\begin{equation}}

\newcommand{\ee}{\end{equation}}

\title{On linearly polarized gluon density at low $x$}

\author{
  A.V.~Kotikov$^{1}$, A.V.~Lipatov$^{2}$}

\begin{document}

\maketitle

\begin{center}
  {\it $^{1}$Joint Institute for Nuclear Research, 141980, Dubna, Moscow region, Russia}\\
  {\it $^{2}$Skobeltsyn Institute of Nuclear Physics, Lomonosov Moscow State University, 119991, Moscow, Russia}

\end{center}

\vspace{0.5cm}

\begin{center}

{\bf Abstract }

\end{center}
\indent
We present the main results obtained in of our recent paper \cite{Abdulov:2023fas}. 
Based on a solution of DGLAP evolution equations for small values of Bjorken variable $x$, a simple analytic
approximation was obtained in  \cite{Abdulov:2023fas} for the perturbative part of the so-called linearly polarized gluon density
${h}_1^{\perp g}(x,b_t^2, Q^2)$  in the leading order of perturbation theory. 

\vspace{1.0cm}


\vspace{1.0cm}

Currently, transverse momentum densities (TMDs) of quarks are being actively studied both experimentally and theoretically
(see, for example, the recent paper \cite{Fernando:2026elp} and references and discussions provided therein).
As for gluons, their TMDs have not been studied sufficiently (recently, the first extrapolation of gluon TMDs was carried
out (see \cite{Anedda:2026cox}) based on data about the Higgs boson obtained at the Large Hadron Collider). 

For an unpolarized proton, there is a distribution of unpolarized gluons, denoted as $f_1^g(x,k_t^2,Q^2)$,
and a distribution of linearly polarized gluons $h^{\perp g}_1(x,k_t^2, Q^2)$ \cite{Mulders:2000sh},
which corresponds to the interference between states with  helicities $\pm 1$.

Within the framework of TMD factorization \cite{Collins:1984kg,CSS1}, the effects of linear polarization of gluons
in the transverse momentum spectra of Higgs bosons, heavy quarkonia, heavy quark pairs, and dijets produced in
unpolarized $pp$  collisions were studied \cite{Sun:2011iw,Scarpa:2019fol,Boussarie:2023izj}. 
It has been suggested that future data from the LHC on the production of $\chi_b$ and $\eta_b$, as well as data
on deep-inelastic scattering on heavy quark pair or dijet production expected at FCC-he and EiCC are promising and
may demonstrate significant effects of $h^{\perp g}_1(x,k_t^2,Q^2)$, which will make it possible to study its
behavior at small values of $x$. 

Theoretical predictions are very sensitive to the consideration of small and large values of
$b_t$ \cite{Boussarie:2023izj}, where $b_t$ is the impact parameter. In this note, we will
focus on the region of small values of $b_t$ and present the analytical expression \cite{Abdulov:2023fas}
for the asymptotic $h^{\perp g}_1(x,b_t^2,Q^2)$ for small values of $x$, which is directly related to
$h^{\perp g}_1(x,k_t^2,Q^2)$ as 
\begin{gather}
f^{g}_1(x,k_t^2,Q^2)=\int\limits_0^{\infty} \,\frac{b_tdb_t}{2\pi}\, J_0(b_tk_t)\, f^{g}_1(x,b_t^2,Q^2), \nonumber \\
h^{\perp g}_1(x,k_t^2,Q^2)=-\int\limits_0^{\infty} \,\frac{b_tdb_t}{2\pi}\, J_2(b_tk_t)\,h^{\perp g}_1(x,b_t^2,Q^2),
\label{fhfh}
\end{gather}
\noindent
where $J_{\nu}(x)$ are Bessel functions. The gluon densities $f^{g}_1(x,b_t^2,Q^2)$ and $h^{\perp g}_1(x,b_t^2,Q^2)$
in the space of impact parameters are more convenient for theoretical analysis.
Indeed, they have the following form:
\begin{gather}
{f}^{g}_1(x,b_t^2,Q^2)={f}^{pt}_g(x,b_t^2,Q^2){f}^{NP}_g(x,b_t^2), \quad {h}^{\perp g}_1(x,b_t^2,Q^2)={h}^{pt}_g(x,b_t^2,Q^2){h}^{NP}_g(x,b_t^2),
 \label{h}
\end{gather}
\noindent
where the perturbative parts ${f}^{pt}_g(x,b_t^2,Q^ 2)$ and ${h}^{pt}_g(x,b_t^2,Q^ 2)$ are determined at low values of $b_t$
from the standard parton distribution functions (PDFs).
  The nonperturbative parts ${f}^{NP}_g(x,b_t^2)$ and ${h}^{NP}_g(x,b_t^2)$  must be obtained based on experimental data.
 
At the leading order (LO) of perturbation theory, the gluon densities  ${f}^{pt}_g(x,b_t^2,Q^2)$ and ${h}^{pt}_g(x,b_t^2,Q^2)$
for small $b_t$ have the following form\cite{Sun:2011iw,Becher:2012yn}:
\begin{gather}
{f}^{pt}_g(x,b_t^2,Q^2) \equiv x {f}^g_1(x,Q^2) + O(a_s), \label{fg} \\
{h}^{pt}_g(x,b_t^2,Q^2) = - 4a_s(Q^2) \int\limits_x^1 \frac{dx_1}{x_1}\left(1-\frac{x}{x_1}\right) \left[C_Af_g(x_1,Q^2) + C_F f_q(x_1,Q^2)\right] + O(a^2_s),  \label{hg}
\end{gather}
\noindent
where
$a_s(Q^2)= \alpha_s(Q^2)/4\pi$ and $C_A=N_c$, $C_F=(N_c^2-1)/(2N_c)$ for the color $SU(N_c)$ group.
Thus, at LO the functions ${f}^{pt}_g(x,b_t^2,Q^2)$ and ${h}^{pt}_g(x,b_t^2,Q^2)$ do not depend on $b_t$.
Therefore, in what follows, we will refer to them as ${f}^{pt}_g(x,Q^2)$ and ${h}^{pt}_g(x,Q^2)$. 

The asymptotic expressions for small values of $x$ for the usual PDF functions of sea quarks and gluons
$f_a(x,Q^2)$ within the framework of the so-called generalized {\it double asymptotic scale method} (DAS) \cite{BF1,Q2evo}
(see also \cite{Rujula,Cvetic1}), can be written as follows:
\begin{gather}
f_a(x,Q^2) = f_a^{+}(x,Q^2) + f_a^{-}(x,Q^2), \nonumber \\
f^{+}_g(x,Q^2) = A_g^+ I_0(\sigma) e^{-\overline d_{+} s} + O(\rho), \quad f^{+}_q(x,Q^2) = A_q^+ \rho I_1(\sigma) e^{-\overline d_{+} s} + O(\rho), \nonumber \\
f^{-}_g(x,Q^2) = A_g^{-} e^{- d_{-} s} + O(x), \quad f^{-}_q(x,Q^2) = A_q e^{-d_{-} s} + O(x),
\label{intro:1}
\end{gather}
\noindent
where $I_{\nu}(\sigma)$ 
are the modified Bessel functions and
\begin{gather}
  A_g^+ = A_g + {4\over 9}A_q, \quad A_g^- = - {4\over 9} A_q, \quad A_q^+ = {N_f	\over 9} A_g^+, \quad A_a = f_a(x,Q_0^2),\\
s=\ln \left[ \frac{a_s(Q^2_0)}{a_s(Q^2)} \right], \quad \sigma = 2\sqrt{\left|\hat{d}_+\right| s \ln \left( \frac{1}{x} \right)}, \quad \rho=\frac{\sigma}{2\ln(1/x)}
\label{intro:1a}
\end{gather}
\noindent
with
\begin{gather}
  \hat{d}_+ = - \frac{12}{\beta_0}, \quad \overline d_{+} = 1 + \frac{20N_f}{27\beta_0}, \quad d_{-} = \frac{16N_f}{27\beta_0},
\label{intro:1b}
\end{gather}
\noindent
which are the singular and regular parts of the anomalous dimensions, 
and $\beta_0 = 11 - 2N_f/3$ is the first coefficient 
of the QCD $\beta$-function.

Using these results, the analytical expression for the linearly polarized gluon density ${h}^{pt}_g(x,Q^2)$ was obtained.  
 It has the following form (see \cite{Abdulov:2023fas}):
\begin{gather}
{h}^{pt}_g(x,Q^2) = h_g^{+}(x,Q^2) + h_g^{-}(x,Q^2), \quad h^{-}_g(x,Q^2) = 0, \nonumber \\
h^{+}_g(x,Q^2) = 4a_s(Q^2) \left\{C_AA_g^+ \left[\frac{1}{\rho} I_1(\sigma)-I_0(\sigma)\right] +C_FA_q^+ \left[I_0(\sigma)-\rho I_1(\sigma)\right] \right\} e^{-\overline d_{+} s}.
\label{8.02h}
\end{gather}
\noindent
Thus, for small $x$, the quantity ${h}^{pt}_g(x,Q^2)$ grows faster than $f^{pt}_g(x,Q^2)$, since $\rho^{-1} \sim \sqrt{\ln(1/x)}$.

Moreover, in \cite{Abdulov:2023fas}, we presented numerical results for the perturbative parts 
${h}^{pt}_g(x,Q^2)$ and ${f}^{pt}_g(x,Q^2)$ of unpolarized and linearly polarized gluon densities in the proton at small $x$. 
The results are presented in Fig. 1, which shows the graphs of the functions ${h}^{pt}_g(x,Q^2)$ and $f^{pt}_g(x, Q^2)$,
as well as their ratio $r^{pt}_h(x,Q^2)={h}^{pt}_g(x,Q^2)/f^{pt}_g(x,Q^2)$ for various values of $Q^2$.

\begin{figure}
	\centering
	\includegraphics[width=7.9cm]{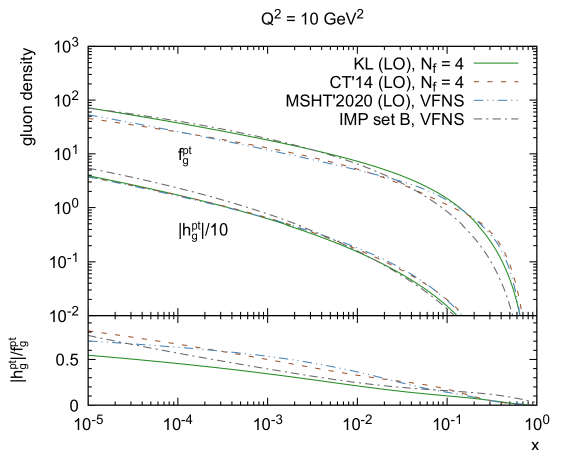}
	\includegraphics[width=7.9cm]{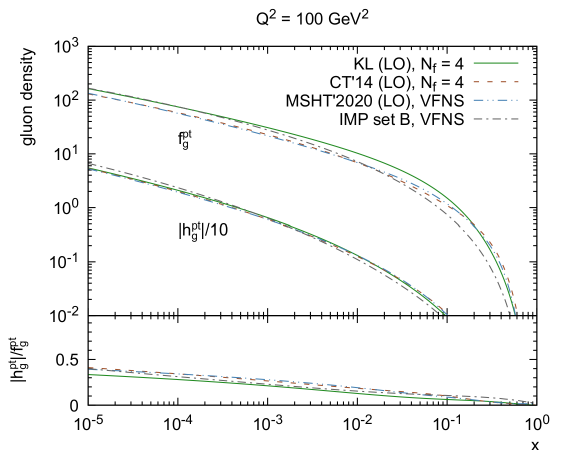}
	\includegraphics[width=7.9cm]{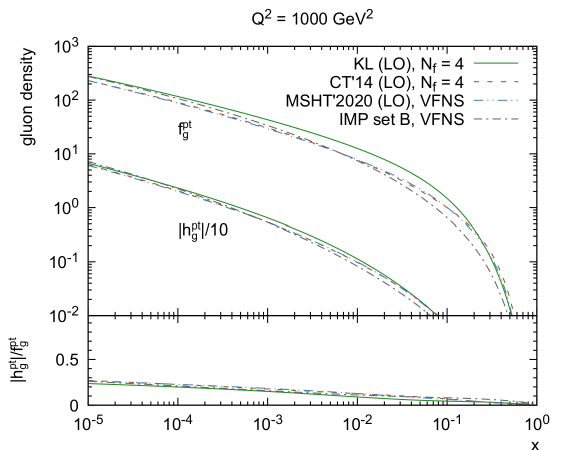}
	\includegraphics[width=7.9cm]{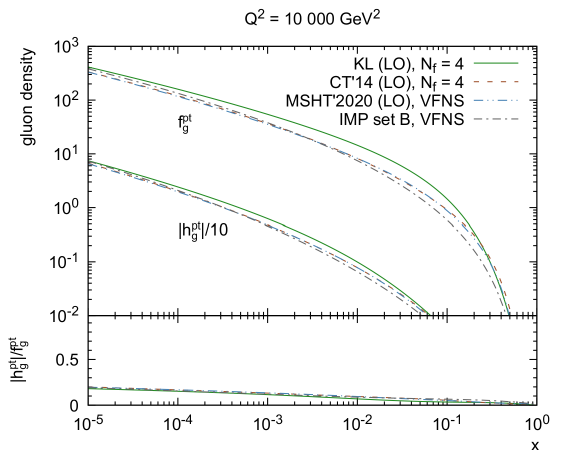}
	\caption{$x$ dependence of $h^{pt}_{g}(x,Q^2)$ (below curves), $f^{pt}_{g}(x,Q^2)$ (upper curves) and their ratio for different $Q^2$ values.}
	\label{fig:1}
\end{figure}

In \cite{Abdulov:2023fas}, we investigated the gluon density ${h}^{\perp g}_1(x,b_t^2,Q^2)$. It would be better to
consider the functions  ${h}^{\perp g}_1(x,b_t^2,Q^2)$ and ${f}^{g}_1(x,b_t^2,Q^2)$ themselves.
However, the non-perturbative parts ${f}^{NP}_g(x,b_t^2)$ and ${h}^{NP}_g(x,b_t^2)$, shown in (\ref{h}), have not been sufficiently
studied at present and are generally considered to be equal (see, for example, \cite{Gutierrez-Reyes:2019rug}), that is,
${f}^{NP}_g(x,b_t^2)={h}^{NP}_g(x,b_t^2)\equiv {f}^{NP}(x,b_t^2)$, where
\begin{gather}
   {f}^{NP}(x,b_t^2)=\exp\left[-\frac{\Bigl(\lambda_1(1-x)+\lambda_2 x+\lambda_3 x(1-x)\Bigr)b_t^2}{\sqrt{1+
         \lambda_4 x^{\lambda_5} b_t^2}}\right]\,.
\label{fNP}
\end{gather}
Several sets for $\lambda_i$ $(i=1, ...,5)$ were obtained in Ref. \cite{Vladimirov:2019bfa}.   
Thus, considering the gluon densities themselves, ${h}^{\perp g}_1(x,b_t^2,Q^2)$ and ${f}^{g}_1(x,b_t^2,Q^2)$, will not provide any
significant additional information, but will only complicate the analysis.

To obtain the results for ${h}^{pt}_g(x,Q^2)$ and $f^{pt}_g(x, Q^2)$, presented in \cite{Abdulov:2023fas}, we used the values
of the phenomenological parameters $A_g$, $A_q$ and $Q_0^2$, which were obtained \cite{Kotikov:2025wft} based on experimental
data on the proton structure function $F_2(x,Q^2)$. 
Furthermore, in \cite{Abdulov:2023fas}, we compared the results (\ref{8.02h}) with the results of numerical calculations
performed using the general formula (\ref{hg}), which employed several modern PDFs, namely CT'14 \cite{Dulat:2015mca},
MSHT'2020 \cite{Bailey:2020ooq}, and IMParton (B) \cite{Wang:2016sfq}. As can be seen, our analytical results are in
good agreement with the corresponding numerical calculations.

It was found that the linearly polarized gluon density ${h}^{pt}_g(x, Q^2)$ grows faster as $x \to 0$ than the
unpolarized gluon distribution $f^{pt}_{g}(x,Q^2)$. This growth is fully consistent with the observation mentioned above.
Fig. 1 clearly shows that the ratio $r^{pt}_h(x, Q^2)$ is quite large, especially at small values of $x$ and $Q^2$.
It should be noted that this result is fully consistent with the studies \cite{Becher:2012yn,Gutierrez-Reyes:2019rug}
devoted to the production of the Higgs boson, in which the contribution of linearly polarized gluons does not exceed 10\%.

In conclusion, we note that within the framework of perturbation theory at the LO level, in \cite{Abdulov:2023fas}, we derived
the simple analytical expression for the asymptotic behavior at small $x$ of the perturbative part of the linearly polarized
gluon density in the proton, ${h}_1^{\perp g}(x,b_t^2, Q^2)$, for small values of $b_t$, and studied its behavior within the
generalized DAS approach. We also found that as $x \to 0$, the linearly polarized gluon distribution grows faster than the
unpolarized $f_1^g(x,b_t^2,Q^2)$. Our analytical results agree well with numerical calculations based on the recent PDFs
obtained by the parametrization groups.
The obtained expressions may be useful for future phenomenological studies.

{\it Acknowledgements.} A.V.K. was supported by the Russian
Science Foundation grant No. 25-22-00576.

\end{document}